\documentclass[%
reprint,
bibnotes,
amsmath,
amssymb,
aip, 
]{revtex4-2}

\usepackage{graphicx}
\usepackage{rotating}
\usepackage{physics}
\usepackage{array}
\usepackage{multirow}
\usepackage{epstopdf}
\usepackage{amsmath}
\usepackage{amsfonts}
\usepackage{setspace}
\usepackage{braket}
\usepackage{xcolor}
\usepackage{adjustbox}
\usepackage{makecell}
\usepackage{nameref} 
\usepackage{hyperref}
\usepackage{dcolumn}% Align table columns on decimal point
\usepackage{bm}% bold math
\usepackage[utf8]{inputenc}
\usepackage[T1]{fontenc}
\usepackage{etoolbox}
\usepackage[normalem]{ulem} % for \sout

\newcommand{\chemint}[2]{\left( #1 \vert #2 \right)}
\newcommand{\gftgreen}{G_{\sigma,pq}(\tau) G_{\sigma',kl}(\tau) G_{\sigma',nm}(-\tau)}
\newcommand{\SupInf}{\textcolor{black}{Supplementary Information}}

\makeatletter
\def\@email#1#2{%
	\endgroup
	\patchcmd{\titleblock@produce}
	{\frontmatter@RRAPformat}
	{\frontmatter@RRAPformat{\produce@RRAP{*#1\href{mailto:#2}{#2}}}\frontmatter@RRAPformat}
	{}{}
}%
\makeatother
\usepackage{xcolor}
\usepackage[normalem]{ulem}

\newif\ifrevision
\revisionfalse

\ifrevision

\newcommand{\deleted}[1]{\textcolor{red}{\sout{#1}}}

\else

\newcommand{\deleted}[1]{}

\fi

\preprint{AIP/123-QED}
\begin{document}
	
	%\preprint{}
	
	\title{Core and Virtual Natural Orbital Truncation of Dynamical Self-Energy in Self-Consistent GF2
	} %Title of paper
	
	\author{Munkhorgil Wang\textsuperscript{*}}
	\email{munkhw@umich.edu}
	\affiliation{Department  of  Chemistry,  University  of  Michigan,  Ann  Arbor,  Michigan  48109,  USA}
	\author{Antoine Marie}
	\affiliation{Faculty of Physics, University of Warsaw, 02-093 Warsaw, Poland }
	\author{Dominika Zgid}
	\affiliation{Department  of  Chemistry,  University  of  Michigan,  Ann  Arbor,  Michigan  48109,  USA}
	\affiliation{Faculty of Physics, University of Warsaw, 02-093 Warsaw, Poland }
	\affiliation{Department of Physics, University of Michigan, Ann Arbor, Michigan 48109, USA }

	\date{\today}
	
	\begin{abstract}
		We investigate the accuracy and computational efficiency of orbital-space truncation in fully self-consistent second-order Green's function theory (GF2). We introduce a natural-orbital (NO) basis constructed from the correlated one-particle density matrix obtained in a single-shot \(G_0W_0@HF\) calculation. Natural occupations are then used to identify orbitals that can be excluded from the dynamical self-energy, while retaining the complete orbital space in the static self-energy and Dyson equation throughout self-consistency. We examine frozen-core (FC), frozen-virtual (FV), and combined FC+FV approximations by calculating first ionization potentials for 17 closed-shell systems from the GW100 set. The results reveal distinct roles of core and virtual orbital truncation. Retaining 50\% of the virtual NOs reduces the computational time for dynamical self-energy evaluation by approximately 40\% per GF2 iteration, with a mean absolute ionization-potential error of 0.037 eV relative to full-space GF2. Combining FC and FV increases the fraction of excluded spatial orbitals to 42.8\% at a virtual occupation cutoff of \(5\times10^{-4}\), while maintaining an ionization-potential error of 0.041 eV, below 1 kcal/mol. In contrast, core freezing alone provides comparatively modest computational savings and becomes the dominant source of error as the virtual space approaches completeness. Despite their coupling through self-consistency, the errors associated with FC and FV become nearly additive as the retained virtual space expands, although substantial error cancellation can occur in individual systems. These findings establish natural-occupation-based virtual truncation as an effective strategy for reducing the computational cost of self-consistent GF2 while preserving the accuracy of valence ionization potentials.

	\end{abstract}
	
	\maketitle %\maketitle must follow title, authors, abstract and \pacs
	
	%\ANT{Please make sure that you use all acronyms consistently across the manuscript. For example, natural orbital is used many times instead of NO.}
	
	%\ANT{We should not call the reference all-electron, every calculations here is all-electron. We should just say that the reference calculations are untruncated or that the reference use the full orbital space.}
	
	\section{Introduction}
	%\ANT{General aesthetic detail: I think figures in a manuscript look better if you use the latex font for the legend and labels.}
	
	Many-body Green's function methods provide a  framework for describing electronic correlation and excitations. The one-particle propagator connects electron addition and removal energies to the spectral function, while its equal-time limit determines the one-particle density matrix.\cite{Hedin65,Golze:GWcompendium:2019} 
	Furthermore, the thermodynamic formulation of Luttinger and Ward expresses the grand potential as a stationary functional of the dressed propagator,\cite{Luttinger60} providing a foundation for conserving self-consistent approximations.\cite{Baym62}
	This intrinsic coupling of spectra, densities, and thermodynamic quantities makes Green's function theory particularly attractive for studying electronic structure, though it also means that any approximation to the propagator can simultaneously impact multiple observables.
	
	One possible approximation to the self-energy is the second-order Green’s function theory (GF2)\cite{Snijders:GF2:1990,Dahlen05,Phillips14,stocgf217,GF2_Sergei19,Pokhilko:local_correlators:2021,kananenka_hybrif_gf2,Tew:qpGF2:reg:2023,Krieger:SRG:qsGF2:2026} in which the self-energy is truncated at second order in the bare Coulomb interaction.
	In its fully self-consistent formulation, the self-energy is constructed from interacting Green's functions, which are updated iteratively through the Dyson equation.
	The fully self-consistent GF2 has been applied to molecular correlation energies,\cite{stocgf217} bond dissociation,\cite{Phillips14} and the description of electronic correlation in extended systems.\cite{Rusakov16,GF2_Sergei19}
	%\replaced{Phillips, Kananenka, and Zgid found a substantially reduced fractional-spin error relative to second-order M{\o}ller--Plesset perturbation theory (MP2), while retaining a small fractional-charge error for the systems studied.\mbox{\cite{Phillips15}} Periodic implementations extended GF2 to solids,\mbox{\cite{Rusakov16}} where subsequent work assessed propagator renormalization and band gaps in insulating materials.\mbox{\cite{GF2_Sergei19}} The finite-temperature formulation also gives access to electronic internal energies, entropies, and free energies.\mbox{\cite{Welden16}} The accuracy and convergence of GF2 remain system dependent. In particular, studies of open-shell systems have identified multiple self-consistent solutions and symmetry breaking in GF2 and $GW$.\mbox{\cite{Pokhilko:local_correlators:2021}} Quasiparticle MP2 and similarity-renormalization-group quasiparticle GF2 use effective one-particle descriptions to regularize second-order perturbation theory.\\cite{Tew:qpGF2:reg:2023,Krieger:SRG:qsGF2:2026}}}
Its finite-temperature formulation also provides access to thermodynamic quantities, including electronic entropies and free energies.\cite{Welden16} Alternative zero-temperature formulations based on truncation of the second-order perturbation theory auxiliary space have also been developed.\cite{Backhouse:AGF2:2020,Backhouse:spectra:2021}

Despite its relatively low perturbation order, the conventional evaluation of the dynamical GF2 self-energy has a computational scaling of $O(n_\tau N^5)$,\cite{Phillips14,stocgf217} where $n_\tau$ is the number of imaginary-time grid points and $N$ is the number of spatial orbitals. Several approaches have been developed to reduce the cost associated with the imaginary-time and frequency representations of Green's functions, including Chebyshev and Legendre polynomial expansions.\cite{Iskakov_Chebychev_2018,grid_super_exponential} 
%\deleted{ provide compact representations of imaginary-time propagators for solving the Dyson equation}
More recently, the intermediate representation and sparse-sampling techniques have enabled compact representations of finite-temperature Green's functions, substantially reducing the number of imaginary-time and Matsubara-frequency points required for numerical calculations.\cite{Yoshimi:IR:2017,liSparseSamplingApproach2020} With these compact time/frequency representations, the orbital dimension remains a major computational bottleneck in the evaluation of the GF2 self-energy.
%\deleted{ Reducing $n$ therefore offers a direct route toward less expensive self-consistent self-energy evaluations. The main scientific question is how large this reduction can become while preserving the accuracy of the spectral quantities of interest. Here, we examine ionization potentials (IPs) and distinguish the consequences of freezing occupied core orbitals, discarding weakly occupied virtual orbitals, and applying both approximations simultaneously.}

%determines the interacting one-particle Green's function by iterating the Dyson equation with a second-order dynamical self-energy.\cite{Snijders:GF2:1990,Dahlen05,Phillips14} GF2 has been assessed for molecular correlation energies\cite{Dahlen05,Phillips14} and has yielded reasonable band gaps for several wide-gap solids.\cite{GF2_Sergei19} 

%\ANT{I would swap this paragraph with the previous one because this one is bibliographical, same as the second paragraph, while the current third paragraph is on your work so the bibliography gets split in two.}
Integral factorization provides a route to reducing the computational cost associated with the orbital dimension. While density fitting (DF), also known as the resolution-of-the-identity (RI) approximation, replaces four-center electron repulsion integrals with contractions over an auxiliary basis~\cite{Whitten:integrals:73,Dunlap:DF:1979}, it does not lead to a lower computational scaling but only to the reduction of the memory footprint.  The computational scaling reductions can be achieved using tensor hypercontraction (THC), which introduces a separable representation of the orbital indices,\cite{Martinez:LS-THC:2012} or interpolative separable density fitting.\cite{Lu:ISDF:2015}
%\deleted{Molecular implementations have assessed this approach for exchange and MP2 and MP3 correlation energies.\mbox{\cite{Lee:THC:2020}} Symmetry-adapted formulations extend it to periodic $GW$ and constrained random-phase approximation calculations.\mbox{\cite{Yeh:THC-GW:2024}}} 
These approaches have been extended to fully self-consistent GF2 and vertex-corrected $GW$ approximations.\cite{Yeh:THC-GW:2024,Pokhilko:THC-GWSOX:2024,Pokhilko:THC-G3W2:2025,Wang:THC-GW:2026}
%\deleted{In our recent work, we used tensor hypercontraction to assess self-consistent $GW$ and self-energy-only vertex corrections with static and dynamic screening for molecular charged excitations.\mbox{\cite{Wang:THC-GW:2026}}} 
Stochastic formulations of GF2 provide an alternative strategy for reducing the cost of the self-energy evaluation.\cite{stocgf217}
%\deleted{ Truncation of the auxiliary space that represents the self-energy offers a further route to lower cost in renormalized second-order perturbation theory \mbox{\cite{Backhouse:AGF2:2020,Backhouse:spectra:2021}} Orbital-space reduction complements these methods by reducing the dimension entering the self-energy diagrams. Its error must be assessed separately from integral-factorization and sampling errors.}

%Reducing the cost of evaluating the dynamic self-energy can make self-consistent calculations more accessible. Integral factorization and orbital-space reduction address different parts of this problem. Tensor hypercontraction has been applied to fully self-consistent GF2 and related Green's function methods to reduce the cost of their correlation diagrams.~\cite{Pokhilko:THC-GWSOX:2024} Orbital truncation instead changes the space in which those diagrams are evaluated. Its usefulness depends on the error in the target observable and on the cost of constructing and using the reduced space.

Complementary to integral factorization, orbital-space truncation reduces the number of orbitals entering the self-energy construction. Two commonly employed strategies are the frozen-core (FC) approximation, which neglects correlation contributions associated with selected occupied core orbitals, and the frozen-virtual (FV) approximation, which restricts the virtual correlation space. We denote the combined approximation by FC+FV.

Within the Green's function framework, the accuracy of FC has been investigated for molecular quasiparticle energies in $G_0W_0$ and self-consistent $GW$ calculations.\cite{bruneval_benchmarking_2013,van_setten_gw100_2015,Tolle:GW:NAF:2024,Marie:scGW:truncation:2026}
%An all-electron FC Kohn--Sham scheme can reduce the valence diagonalization problem while maintaining orthogonality to fixed core orbitals.\cite{Yu:frozen:2021} 
In fully self-consistent GF2, however, restricting the correlation space introduces an additional consideration: changes in the dynamical self-energy affect the interacting Green's function and, consequently, the correlated density matrix and static self-energy. In the approximation investigated here, orbital truncation is applied exclusively to the dynamical self-energy, while the static self-energy and Dyson equation retain the full orbital space. The core contribution to the static mean field is therefore updated throughout the self-consistent calculation.
%\deleted{ This distinction must be taken into account when comparing frozen-core errors and computational costs across methods.}

At a fixed retained dimension, the error of an FV approximation depends on which virtual orbitals are retained, as illustrated by correlated virtual-space selection in wave-function methods.\cite{Sosa:reducedvirt:1989,Landau:FNO:IP:2010} This motivates an ordering informed by electronic correlation. Natural orbitals (NOs), the eigenvectors of the one-particle density matrix, provide an occupation-based ordering for virtual-space reduction.\cite{Lowdin:NO:1955,Lowdin:Shull:NO:1956,Pokhilko:NO:correlators:2023} Correlated densities have been used to construct compact orbital spaces in several methods. Abrams and Sherrill used subsets of NOs generated by configuration interaction with singles and doubles to improve small-space full configuration interaction benchmarks.\cite{Sherrill:NOsCI:03} 
Sosa and co-workers proposed selecting a reduced virtual space from a low-order correlated density,\cite{Sosa:reducedvirt:1989} and Taube and Bartlett developed frozen NOs from the virtual block of a second-order M{\o}ller--Plesset perturbation theory (MP2) density matrix for coupled-cluster theory,\cite{Bartlett:FNO:05} followed by analytical gradients and applications to molecular structures and reaction pathways.\cite{Bartlett:FNO:08} DePrince and Sherrill combined frozen NOs with density fitting and Cholesky decomposition to reduce the cost of coupled-cluster calculations.\cite{DePrince:FNO:DFCC:2013}

The accuracy of virtual truncation also depends on the target observable. Landau and co-workers assessed MP2-based frozen NOs for calculating ionization potentials (IPs) with equation-of-motion coupled-cluster theory.\cite{Landau:FNO:IP:2010} Mukhopadhyay and co-workers tested state-specific frozen NOs and natural auxiliary functions for IP-ADC(3) on GW100.\cite{Mukhopadhyay:FNO:IPADC:2023} Hu and co-workers examined frozen NO constructions for electron affinities in EOM-CCSD.\cite{Hu:FNO:EOMEA:2026} For open-shell references, Pokhilko, Izmodenov, and Krylov showed that independently truncated spin spaces can become unbalanced. They developed an adapted selection procedure for spin-flip calculations and magnetic properties.\cite{Pavel:OSFNO:2019} These results motivate a separate assessment of truncation based on natural occupations for self-consistent GF2 IPs. The occupation threshold controls the retained space but the associated IP error must be determined for the chosen calculation.

Within the Green's function framework, Monzel, Holzer, and Klopper employed natural virtual orbitals constructed from MP2 and direct-MP2 density matrices to reduce the computational cost of molecular $GW$ calculations.\cite{Monzel:NVO:GW:2023}
Correlated density matrices obtained from GF2 and $GW$ have also been used to construct active orbital spaces in self-energy embedding theory.\cite{Tran_GW_SEET,Rusakov:SEET:2019} These developments motivate the use of correlated NOs for reducing the orbital dimension of fully self-consistent GF2.
%\deleted{ can a virtual space selected before the GF2 iterations preserve the ionization potential as the propagator and self-energy are updated? Here we construct natural orbitals from the full spin-summed one-particle density matrix of a one-shot \mbox{$G_0W_0$} calculation. We hold these orbitals and their occupation ordering fixed throughout the GF2 iterations and compare the resulting ionization potentials with full-space GF2.}

In this work, we construct one global NO basis from the full one-particle density matrix of a one-shot $G_0W_0$ calculation. This construction includes the occupied and virtual sectors and their couplings. Density matrices derived from $GW$ have been assessed for molecules.\cite{Bruneval:linearized_density:2019,Bruneval:linearized_density:2021} %\deleted{Natural orbitals from GF2 and $GW$ density matrices have also been used to select active spaces in self-energy embedding theory.\cite{Tran_GW_SEET,Rusakov:SEET:2019}} 
Standard Gaussian-basis $G_0W_0$ implementations with density fitting can scale quartically with the orbital dimension.\cite{Visscher:qpGW:scaling:2021} This scaling and the one-shot evaluation motivate using $G_0W_0$ for orbital preparation before the GF2 self-energy iterations.\cite{Phillips14,Green:2025} 
% These two next sentences are technical and already explained in your section 2, no need to put them in them here I think
%We transform the atomic-orbital integrals to the common orthonormal NO basis before GF2 iteration. 
%The esulting NO basis and the selected correlation space remain fixed throughout the self-consistent GF2 iterations, while the interacting Green's function and correlated density matrix are updated.

The three approximations considered in this work (FC, FV and FC+FV) select orbitals in the same NO basis. We compare their IPs with full-space GF2 in that basis, examining threshold convergence, outliers, and departures from additivity. Section~\ref{sec:theory} introduces the fully self-consistent GF2 method and defines the retained spaces and the restrictions on the self-energy indices, Sec.~\ref{sec:computational} describes the benchmark and error measures, and Sec.~\ref{sec:results} presents the results.

\section{Theory}\label{sec:theory}
\subsection{Finite-temperature Green's functions} 
%The finite-temperature one-particle Green's function is formulated in the grand-canonical \subsection{Finite-temperature Green's functions}
The many-body Hamiltonian is written as the sum of the one-electron Hamiltonian and the electron–electron interaction,
\begin{equation}
	\hat H=\hat H_0+\hat V_{\mathrm{ee}},   
\end{equation}
where
\begin{equation}
	\hat H_0=\sum_{\sigma}\sum_{pq}h_{pq}
	\hat a^\dagger_{p\sigma}\hat a_{q\sigma}
\end{equation}
contains the kinetic energy and electron–nuclear interaction, with $h_{pq}$ denoting the corresponding one-electron matrix elements. The electron–electron interaction is given by
\begin{equation}
	\hat V_{\mathrm{ee}}=
	\frac{1}{2}\sum_{\sigma\sigma'}
	\sum_{pqrs}(pq|rs)
	\hat a^\dagger_{p\sigma}
	\hat a^\dagger_{r\sigma'}
	\hat a_{s\sigma'}
	\hat a_{q\sigma},
\end{equation}
where $(pq|rs)$ are the two-electron Coulomb integrals in the chemists' notation
%are expressed in chemists' (11|22) notation as
\begin{align}
	\chemint{pq}{rs}=&\int 
	\phi_p^*(\mathbf{r}_1)\phi_q(\mathbf{r}_1)\frac{1}{|\mathbf{r}_1-\mathbf{r}_2|}
	\phi_r^*(\mathbf{r}_2)\phi_s(\mathbf{r}_2)
	d\mathbf{r}_1\,d\mathbf{r}_2.
\end{align}

Here, $p,q$ denote spatial orbitals forming a basis, and $\sigma\in\{\alpha,\beta\}$ labels the spin block. In general, such a basis does not need to be orthogonal; however, in this paper, an orthonormal basis is employed.
In this work, a particular construction of the specific NO basis employed  is described in Sec.~\ref{sec:no}.
The operators $a_{p\sigma}$ and $a^\dagger_{p\sigma}$ are the annihilation and creation operators, respectively, and $\hat{N}=\sum_{\sigma,p}a_{p\sigma}^{\dagger}a_{p\sigma}$ is the electron-number operator.

To reduce the cost of integral storage and subsequent tensor contractions, we employ the density-fitting\deleted{, also known as resolution-of-the-identity,} approximation
\cite{Whitten:integrals:73,Dunlap:DF:1979,Eichkorn:RIbasis:95},
\begin{equation}
	\chemint{pq}{rs}\approx\sum_Q V_{pq}(Q)V_{rs}(Q),
\end{equation}
where $Q$ indexes the auxiliary basis functions.

Using the notation defined above, the finite-temperature spin-unrestricted one-particle Green's function in the grand-canonical ensemble is expressed as~\cite{Matsubara:1955,Dahlen05}
\begin{align}
	G_{\sigma,pq}(\tau) = -\frac{1}{Z}\mathrm{Tr} &\left[e^{-(\beta - \tau)(\hat{H} - \mu \hat{N})}a_{p\sigma}e^{-\tau(\hat{H} - \mu \hat{N})}a_{q\sigma}^{\dagger}\right],
	\label{eq:green_time} \\
	Z &= \mathrm{Tr}\left[e^{-\beta(\hat{H} - \mu \hat{N})}\right],
	\label{eq:partition}
\end{align}
where  $\mu$ is the chemical potential, $\tau$ is the imaginary time with $0<\tau<\beta$, and $\beta=(k_B T)^{-1}$ is the inverse temperature, with $k_B$ denoting the Boltzmann constant.

%The one-body Green's function in Eq.~\eqref{eq:green_time} is expressed in spatial orbitals. The equations in this subsection use the spin-restricted formalism, in which $G$ represents either of the two identical spin blocks. 

The fermionic Green's function satisfies the antiperiodic boundary condition $G(\tau+\beta)=-G(\tau)$. Its Matsubara frequencies are  $\omega_n=\frac{(2n+1)\pi}{\beta}$, $n\in\mathbb{Z}$.\cite{Dahlen05,Rusakov16}
The imaginary-time and Matsubara-frequency representations are
related by the continuous-time Fourier transform and its inverse, respectively
\begin{subequations}
	\begin{align}
		G_{\sigma,pq}(i\omega_n)&=\int_0^\beta d\tau G_{\sigma,pq}(\tau)e^{i\omega_n\tau},\\
		G_{\sigma,pq}(\tau)&= \frac{1}{\beta}\sum_{n\in\mathbb{Z}}G_{\sigma,pq}(i\omega_n)e^{-i\omega_n\tau}.
	\end{align}
\end{subequations}

%We define $\hat{H}_0$ as the one-electron Hamiltonian
%that contains the kinetic energy and the
%electron–nuclear interaction. 
The corresponding noninteracting Green's function $G_0$ is expressed as
\begin{equation}
	G_0(i\omega_n)=\left[(i\omega_n+\mu)I-h\right]^{-1}.
	\label{eq:gzero}
\end{equation}
Interaction effects relative to this reference are described by the self-energy, which is separated into a frequency-independent (static) contribution  and a frequency-dependent (dynamic) contribution,\cite{Green:2025,Greenv100:2026}
\begin{equation}
	\Sigma(i\omega_n)=\Sigma^\infty+\tilde{\Sigma}(i\omega_n).
\end{equation}
The interacting Green's function is then defined by the Dyson equation,
\begin{equation}
	G^{-1}(i\omega_n)=G_0^{-1}(i\omega_n)-\Sigma(i\omega_n).
	\label{eq:dyson}
\end{equation}
%The definition of the self-energy must be consistent with the choice of $H_0$.

The correlated density matrix for each spin block follows from the equal-time limit of the interacting Green's function
\begin{equation}
	\gamma_{\sigma,pq}=\langle a_{q\sigma}^\dagger a_{p\sigma}\rangle
	=G_{\sigma,pq}(0^-)=-G_{\sigma,pq}(\beta^-),
	\label{eq:density_endpoint}
\end{equation}
and the total number of electrons in an orthogonal basis is expressed as
\begin{equation}
	N_e=\sum_\sigma\mathrm{Tr}[\gamma_\sigma].
	\label{eq:num_e}
\end{equation}

%\subsection{Electron repulsion integrals and density fitting}

\subsection{Fully self-consistent second-order Green's function theory}
\begin{figure}[b]
	\centering
	\includegraphics[width=1\linewidth]{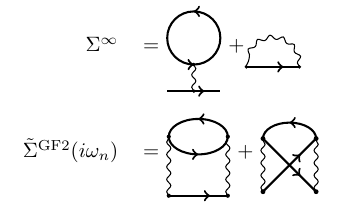}
	\caption{
		Diagrammatic representation of the static and dynamic self-energy components in GF2.  The bold straight lines and wavy lines denote dressed one-particle Green's functions and the bare Coulomb interaction, respectively.
		The upper panel shows the static self-energy, $\Sigma^{\infty}$, composed of Coulomb  and exchange diagrams.
		The lower panel illustrates the dynamical second-order self-energy, $\tilde{\Sigma}^{\mathrm{GF2}}(i\omega_n)$, which includes the second-order Coulomb  and exchange contributions.}
	\label{fig:diagram}
\end{figure}

The fully self-consistent GF2 method\cite{Snijders:GF2:1990,Phillips14,Rusakov16,stocgf217,GF2_Sergei19}, see Figure~\ref{fig:diagram}, approximates the self-energy by retaining first- and second-order skeleton diagrams in the bare electron–electron interaction.

The first-order Hartree and exchange diagrams form the static self-energy, $\Sigma^\infty$, while the second-order direct and exchange diagrams constitute the dynamic self-energy, $\tilde{\Sigma}^{\mathrm{GF2}}$.
The skeleton diagrams are written in terms of dressed Green's functions (bold lines), which are obtained from the Dyson equation [see Eq.~\eqref{eq:dyson}].
Consequently, these equations need to be solved self-consistently.

The static self-energy, expressed in the unrestricted formalism, is constructed from the correlated one-particle density matrix $\gamma$,
\begingroup
\small
\begin{equation}
	\Sigma_{\sigma,ij}^{\infty}
	=\sum_{\sigma',pq,Q}V_{ij}(Q)\gamma_{\sigma',qp}V_{pq}(Q)-
	\sum_{pq,Q}V_{ip}(Q)\gamma_{\sigma,pq}V_{qj}(Q).
	\label{eq:hf}
\end{equation}
\endgroup
During the self-consistent procedure, both spin components of the density are updated as in Eq.~\eqref{eq:density_endpoint} by employing the interacting GF2 Green's function.

The dynamical self-energy is evaluated most conveniently in imaginary time~\cite{Phillips14,Rusakov16,Green:2025,Greenv100:2026}
\begingroup
\setlength{\multlinegap}{2pt}
\begin{multline}
	\tilde{\Sigma}_{\sigma,ij}^{\mathrm{GF2}}(\tau) =
	-\sum_{\substack{\sigma',QQ' \\ klmnpq}} \gftgreen \\
	\times V_{ip}(Q)V_{mk}(Q)\, \left[V_{qj}(Q')V_{ln}(Q') - V_{lj}(Q')V_{qn}(Q')\delta_{\sigma\sigma'}\right].
	\label{eq:gf2}
\end{multline}
\endgroup
%The sums run over the orbital basis.
The two terms in the square brackets correspond to the second-order direct and exchange contributions, respectively.
The resulting $\tilde{\Sigma}^{\mathrm{GF2}}(\tau)$ is transformed to Matsubara frequency and combined with $\Sigma^\infty$ to subsequently obtain, via the use of the Dyson equation (Eq.~\eqref{eq:dyson}), the new dressed one-particle Green's function. 
All Green's functions in Eqs.~\eqref{eq:hf} and \eqref{eq:gf2} are then
updated to obtain the corresponding self-energies.
This procedure is repeated until the Green's function, self-energy, and total electronic energy satisfy a given convergence criterion.
Note that this self-consistency procedure couples the static and dynamical contributions.

%Green's function from a given iteration determines the density matrix and both parts of the self-energy, which in turn determine an updated Green's function through Eq.~\eqref{eq:dyson} that is used in the next iteration. 

\subsection{Natural orbitals from the \texorpdfstring{$G_0W_0$}{G0W0} density}
\label{sec:no}
%\ANT{Make sure the definition of the density matrix in spin orbitals is consistent with your first definition of $G$.}

In this work, we employ a spatial natural-orbital (NO) basis constructed from the one-particle density matrix obtained in a one-shot $G_0W_0$ calculation starting from a Hartree--Fock (HF) reference. We denote this starting point by $G_0W_0$@HF. The spin-resolved density matrices, $\gamma^{G_0W_0}_{\sigma,pq}$, are obtained from the corresponding $G_0W_0$ Green's functions using Eq.~\eqref{eq:density_endpoint}. We then construct a common spatial-orbital basis by diagonalizing the spin-summed density matrix,\cite{Pokhilko:NO:correlators:2023}
\begin{equation}
	\gamma^{G_0W_0}
	=
	\gamma^{G_0W_0}_{\alpha}
	+
	\gamma^{G_0W_0}_{\beta}.
\end{equation}
All systems considered here are closed-shell, with $\gamma^{G_0W_0}_{\alpha}
=\gamma^{G_0W_0}_{\beta}$.
In this case, diagonalizing the full spin-summed density, including its occupied–virtual blocks, gives the spin-summed NOs and their natural occupations $n_p$~\cite{Szabo_ostlund,Pokhilko:NO:correlators:2023,Tran_useet} such that $0\leq n_p\leq2$.\cite{Coleman:RDM:1963} These occupations are later used to determine the orbital ordering necessary to choose frozen orbitals. 

We transform the one-electron Hamiltonian, density-fitting tensors, and the HF starting guess to this basis before initiating the GF2 iterations. The NO basis and the selected orbital subspace remain fixed throughout self-consistency, while the interacting Green's function, correlated density matrix, and full-space static self-energy are updated during the GF2 self-consistency.

Constructing the NO basis from one-shot $G_0W_0$@HF provides a computationally attractive alternative to conventional NOs from MP2. In the imaginary-time density-fitted formulation employed here, the dominant computational cost of $G_0W_0$ scales as $\mathcal{O}(n_\tau N^2_{aux}N^2)$,\cite{Forster:2020,Yeh:GPU:GW:2022} compared with the $\mathcal{O}(N^5)$ scaling of conventional canonical MP2 density-matrix construction\cite{Kallay:NO-CC2:2017} and the $\mathcal{O}(n_\tau N^5)$ per-iteration cost of GF2,\cite{Phillips14,Green:2025} where $N$ is the number of spatial orbitals and the auxiliary basis $N_{aux}$ size is assumed to grow linearly with $N$. Moreover, the correlated one-particle density matrix is directly accessible within the same finite-temperature Green's function framework, enabling a consistent basis construction.\cite{Yeh:GPU:GW:2022,Green:2025}

%\ANT{In my opinion this is a valuable analysis because $G_0W_0$ NOs are not often used. It is worth putting in the main text. I would move this paragraph and the data from SupInf at the start of the results section.}
%\deleted{To assess the quality of the virtual space generated from the $G_0W_0$ density, we compare canonical HF virtual orbitals with natural virtual orbitals obtained from MP2~\cite{Weigend:RIMP2grad:97,Aquilante:CDMP2:07,Hackbush:CP:MP2:2011}, direct MP2 (dirMP2)~\cite{Monzel:NVO:GW:2023}, and $G_0W_0$~\cite{G0W0_Pickett84,G0W0_Hybertsen86} density matrices for HF in the def2-TZVPP basis. Using a common occupied HF space and CCSD as an independent correlation method, we find that the three correlated orbital-selection procedures yield similar correlation-energy errors at matched retained virtual dimensions and substantially outperform selection based on canonical HF orbital energies. These results support the use of the $G_0W_0$ density as a practical alternative to MP2-based orbital selection, particularly within the imaginary-time Green's function framework. Table~S1 of the \SupInf\ gives the numerical comparison.}'s function framework. Table~S1 of the \SupInf\ gives the numerical comparison.

\subsection{Orbital restrictions in the dynamical self-energy}
\label{sec:fc_index_restriction}

\begin{figure}[!ht]
	\centering
	\includegraphics[width=\columnwidth]{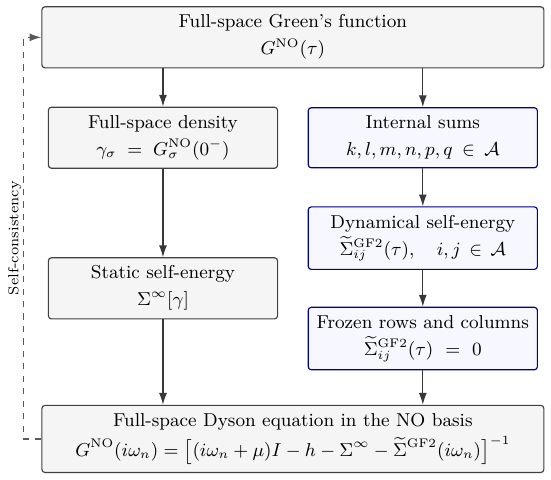}
	\caption{Self-consistent GF2 in the NO basis. Only the dynamical self-energy is restricted to the retained orbitals $\mathcal A$. All internal sums run over $\mathcal A$, and matrix elements vanish if either external index lies outside $\mathcal A$. The density, static self-energy, and Dyson equation use a complete orbital space.}
	\label{fig:scfvno}
\end{figure}

The complete orbital space is divided into frozen and retained orbitals.
In this manuscript, orbital freezing is applied only to the dynamical GF2 self-energy, $\tilde{\Sigma}^{\mathrm{GF2}}$. The static self-energy $\Sigma^\infty$ is evaluated in the complete orbital space, and the Dyson equation is also solved in the complete space. Restricting the dynamical self-energy will nevertheless result in a modification of  the interacting Green's function and its density matrix, thereby leading to an update of the full-space static self-energy $\Sigma^\infty$.

In the evaluation of the dynamical self-energy from  Eq.~\eqref{eq:gf2} all the indices are restricted to the retained orbital space. This means that frozen orbitals are excluded both from the internal summation indices $k,l,m,n,p,q$, and from the external indices $i,j$. These restrictions apply to the dynamical self-energy only, while the Green's function remains defined in the complete orbital space. The same construction is used for the FC, FV, and combined FC+FV calculations. 

We order the spatial NOs by decreasing spin-summed occupation.
For each even-electron system considered here, the first $N_e/2$ spatial orbitals form the occupied-like sector $\mathcal O$, and the remaining orbitals form the virtual-like sector $\mathcal V$.
This partition is defined by the source density described in Sec.~\ref{sec:no}. 
Let $\mathcal C\subseteq\mathcal O$ denote the set of orbitals selected for core freezing. We retain the virtual-like orbitals with $n_p\geq\epsilon$ in $\mathcal V_\epsilon\subseteq\mathcal V$.

In this work, we define the following approximations together with their orbital spaces:
AE all electron/orbital approximation, i.e., full orbital space
\begin{equation}
	\mathcal A_{\mathrm{AE}} = \mathcal O\cup\mathcal V;
\end{equation}
FC approximation  
\begin{equation}    
	\mathcal A_{\mathrm{FC}} = (\mathcal O\setminus\mathcal C)\cup\mathcal V;
\end{equation}
FV approximation
\begin{equation}    
	\mathcal A_{\mathrm{FV}} = \mathcal O\cup\mathcal V_\epsilon;
\end{equation}
FC together with FV (FC+FV) approximation         \begin{equation}      
	\mathcal A_{\mathrm{FC+FV}} = (\mathcal O\setminus\mathcal C)\cup\mathcal V_\epsilon.
\end{equation}
Note that FC-only calculations retain the complete virtual space. 
%\replaced{In this work, we use all-electron GF2 (AE) in the same NO basis as the reference. Figure~\ref{fig:scfvno} shows how the retained space enters the self-consistent GF2 cycle.}{
	We use full-space AE GF2 in the same NO basis as the reference. Figure~\ref{fig:scfvno} shows how the retained space enters the self-consistent GF2 cycle. 	Core and virtual restrictions each change the dynamical self-energy contractions and the subsequent self-consistent response. We evaluate the combined restriction explicitly to assess whether the separate effects are additive.
	
	Although the NO basis and the selected subspace of retained orbitals  remain fixed throughout the GF2 iterations, self-consistency allows the Green's function, correlated density matrix, and full-space static self-energy to relax in response to the dynamical correlation evaluated within the retained orbital space.~\cite{Phillips14,Green:2025} Converged results will therefore retain a dependence on the orbitals retained.~\cite{Pokhilko:local_correlators:2021}

	\section{Computational Details}
	\label{sec:computational}
	The benchmark set used in this work comprises 17 closed-shell atoms and small molecules from the GW100 set.\cite{van_setten_gw100_2015} \deleted{The same systems enter the FC, FV, FC+FV, and additivity comparisons.} 
	In Table~S1 of the \SupInf\, we list the GW100 identifiers, orbital counts, reference full-space GF2 IPs, and FC shifts. In Tables~S2 and S3, we give the signed FV and FC+FV shifts, respectively. 
	%Section~\ref{sec:cost} describes the timing measure.
	
	The geometries are taken from Ref.~\citenum{van_setten_gw100_2015}. We use the def2-TZVPP basis set for all benchmark calculations.\cite{Weigend:def2_tq:2005} Molecular integrals and all-electron HF initial guesses are generated with PySCF.\cite{PYSCF:2020,PySCF:2026} Density-fitting auxiliary bases, employed in this work, use PySCF's augmented even-tempered basis procedure with $\beta_{\mathrm{ETB}}=2.0$. The GF2 calculations are unrestricted and are performed with \texttt{Green/WeakCoupling} version 1.0.0\cite{Green:2025,Greenv100:2026} at $\beta=1000$ a.u.$^{-1}$, with a convergence tolerance of $10^{-7}$ a.u. and a 0.5 damping parameter. The intermediate-representation fermionic grid\cite{Yoshimi:IR:2017,liSparseSamplingApproach2020} uses the dimensionless parameter $\Lambda=10^6$ and contains 178
	\deleted{interior} imaginary-time nodes and 176 Matsubara frequencies. \deleted{The solver appends the one-sided endpoints at $0$ and $\beta$,
		giving $n_\tau=178$ time points in total.} In this closed-shell benchmark, the converged $\alpha$ and $\beta$ Green’s-function blocks agree within numerical tolerance.
	
	%The fixed NO basis described in Sec.~\mbox{\ref{sec:no}} is constructed from the \mbox{$G_0W_0@\mathrm{HF}$} density, which is obtained in the first iteration of the self-consistent \mbox{$GW$} solver in \mbox{\texttt{Green/WeakCoupling}}. In such a case, the Hartree--Fock Fock matrix is used as the static self-energy contribution}

%Starting from the HF Green's function, we evaluate the first iteration of the  self-consistent $GW$ in \texttt{Green/WeakCoupling} yielding the dynamical self-energy that is subsequently used in  the Dyson equation with the HF Fock matrix as the static contribution. The updated Green's function gives the spin-resolved density \eqref{eq:density_endpoint}. 
%We diagonalize the spin-summed density to obtain the fixed natural-orbital basis shown in Sec.~\ref{sec:no} used in the GF2 calculations.} 
We obtain the NO basis as described in Sec.~\ref{sec:no} from the $G_0W_0@\mathrm{HF}$ procedure corresponding to the first iteration of the self-consistent $GW$ starting from HF orbitals in the \texttt{Green/WeakCoupling} package.
Virtual selection uses spin-summed occupation cutoffs of $1\times10^{-2}$, $5\times10^{-3}$, $1\times10^{-3}$, $5\times10^{-4}$, and $1\times10^{-4}$. A separate fixed-fraction rule retains $\lceil N_{\mathrm{virt}}/2\rceil$ virtual-like orbitals. 

In this benchmark, to define the core orbitals, we use the following terminology. The core or large-core $N_{\mathrm{core}}$ orbitals are defined as the preceding-period noble-gas core. Each atom contributes the number of spatial orbitals in the assigned shells, namely $[\mathrm{He}]$ ($1s$) for Li--Ne, $[\mathrm{Ne}]$ ($1s$, $2s$, $2p$) for Na--Ar, and $[\mathrm{Ar}]$ ($1s$, $2s$, $2p$, $3s$, $3p$) for the fourth-period elements in the benchmark. 
For third-period elements such as Na and Mg, we also define a small-core partition in which only $1s$ is frozen.
These controls probe the role of the  $2s,2p$ shells for Na and Mg. 

We use Nevanlinna analytical continuation of the Matsubara Green's function to obtain the spectral function.\cite{Fei:Nevanlinna:2021,huangRobustAnalyticContinuation2023} In the complete orthonormal NO basis, the spectral function is defined as
\begin{equation}
A(\omega)=-\frac{1}{\pi}\mathrm{Im}
\left[\mathrm{Tr}[G(\omega)]\right].
\label{eq:spectral_function}
\end{equation}
\deleted{where $\eta>0$ is the broadening parameter. If the continuation specifies frequencies relative to the chemical potential $\mu$, the removal-peak energy on the vacuum scale is $\varepsilon_{\mathrm{peak}}=\omega_{\mathrm{peak}}+\mu$.} 
%We use the assigned first electron-removal peak to determine the first IP. The negative removal-peak energy $\varepsilon_{\mathrm{peak}}$ is referenced to the vacuum energy zero and gives the positive ionization potential $\mathrm{IP}=-\varepsilon_{\mathrm{peak}}$.
We evaluate the Nevanlinna continuation on 60\,001 uniformly spaced real-frequency points over $[-2,2]$~a.u. at a broadening of $\eta=0.001$~a.u. and interpolate the selected peak positions. For broadening-sensitive peak assignments, the spectral functions are  additionally evaluated at $\eta=0.0025$ and $0.005$~a.u. to verify the robustness of the principal electron-removal feature and minimize the risk of assigning spurious peaks arising from analytic continuation. Each truncated IP is paired with the full-space GF2 IP of the same system at the same broadening. We report the signed shift
\begin{equation}
\Delta\mathrm{IP}=\mathrm{IP}_{\mathrm{truncated}}-\mathrm{IP}_{\mathrm{full}}.
\end{equation}
We adopt a chemical accuracy target of 1 kcal/mol ($\approx 0.043$ eV) for the mean absolute IP change due to truncation relative to full-space GF2. Section~\ref{sec:virtual_addivivity} discusses the scale of the additivity residuals.

%The separate frozen-core series for the Na$_2$--Ar$_2$ dimers is described in Sec.~S2 of the \SupInf. That series tests frozen AO, SAO, MO (HF density), and NO ($G_0W_0$@HF density) representations using representation-specific references and a different occupied-peak selection rule. \replaced{It also provides an all-electron NO-to-canonical-MO check for the six systems with converged calculations in both bases.}{These tests demonstrate that full orbital freezing in the MO and NO representations yields more robust convergence than freezing orbital indices directly in the nonorthogonal AO representation, motivating the use of an orthonormal NO basis in the present work.}

All timing benchmarks were executed on compute nodes equipped with AMD EPYC 7502 32-Core processors using 8 MPI ranks and 16 CPU cores per rank. For each system, the full-space GF2 reference and all truncated calculations were run under identical parallelization settings, recording the average wall time per iteration for the dynamical self-energy evaluation, with each iteration timed as the maximum across all MPI ranks.

\section{Results and Discussion}\label{sec:results}

\subsection{Effect of the density matrix on virtual orbital selection}
\label{sec:virtual-density-comparison}

%We first compare virtual orbital selections based on different input density matrices.This is done for hydrogen fluoride using coupled cluster with singles and doubles (CCSD) in the def2-TZVPP basis set with the def2-TZVPP-JKFIT auxiliary basis. \added{We retain the same five occupied restricted Hartree--Fock (RHF) orbitals in every calculation. To isolate the effect of virtual orbital selection, we diagonalize only the $40\times40$ virtual block of each spin-summed density matrix in the RHF basis. In the GF2 benchmark, we diagonalize the full density matrix, including the occupied--virtual blocks, as described in Sec.~\ref{sec:no}.}

We first examine how the choice of density matrix for virtual orbital selection affects the self-consistent GF2 total energy of hydrogen fluoride. We use the same UHF reference, def2-TZVPP orbital basis, and def2-TZVPP-JKFIT auxiliary basis in all calculations.

\begin{table}[!htbp]
\centering
\caption{Effect of virtual orbital selection on the GF2 total energy
	of hydrogen fluoride. $N_{\mathrm{trunc}}$ is the number of virtual
	orbitals discarded out of 40. Errors $\Delta E=E_{\mathrm{trunc}}-
	E_{\mathrm{full}}$ are in $10^{-3}$ a.u., with
	$E_{\mathrm{full}}=-100.3542554906$~a.u.}
\label{tab:virtual-density-comparison}
\small
\renewcommand{\arraystretch}{1.13}
\setlength{\tabcolsep}{2pt}
\begin{tabular*}{\columnwidth}{@{\extracolsep{\fill}}lcrcrcr@{}}
	\hline\hline
	\multicolumn{7}{c}{\textbf{(a) Fixed occupation cutoff}}\\[2pt]
	& \multicolumn{2}{c}{MP2} & \multicolumn{2}{c}{dirMP2} & \multicolumn{2}{c}{$G_0W_0$}\\
	Cutoff & $N_{\mathrm{trunc}}$ & $\Delta E$ & $N_{\mathrm{trunc}}$ & $\Delta E$ & $N_{\mathrm{trunc}}$ & $\Delta E$\\
	\hline
	$1\times10^{-2}$ & 37 & 181.06 & 36 & 136.93 & 37 & 180.90\\
	$5\times10^{-3}$ & 36 & 136.88 & 31 & 47.44 & 36 & 135.19\\
	$1\times10^{-3}$ & 30 & 44.26 & 27 & 42.28 & 29 & 39.38\\
	$5\times10^{-4}$ & 25 & 36.52 & 19 & 22.72 & 24 & 34.25\\
	$1\times10^{-4}$ & 11 & 1.38 & 10 & 0.61 & 10 & 0.63\\[2pt]
	\hline
\end{tabular*}\par
\begin{tabular*}{\columnwidth}{@{\extracolsep{\fill}}crrrr@{}}
	\multicolumn{5}{c}{\textbf{(b) Energy error at fixed }$N_{\mathrm{trunc}}$}\\[2pt]
	$N_{\mathrm{trunc}}$ & UHF & MP2 & dirMP2 & $G_0W_0$\\
	\hline
	30 & 211.41 & 44.26 & 44.16 & 41.27\\
	21 & 117.83 & 27.46 & 27.55 & 26.41\\
	\hline\hline
\end{tabular*}
\end{table}

We construct the NOs from the MP2,\cite{Weigend:RIMP2grad:97,Aquilante:CDMP2:07,Hackbush:CP:MP2:2011} direct MP2 (dirMP2),\cite{Monzel:NVO:GW:2023} and $G_0W_0$\cite{G0W0_Pickett84,G0W0_Hybertsen86} density matrices. For dirMP2, we retain only the direct contribution to the unrelaxed MP2 density correction in both the occupied and virtual blocks. We obtain the $G_0W_0$ density from Eq.~\eqref{eq:density_endpoint} after a single Dyson update of the UHF Green's function. In each case, we diagonalize the full spin-summed density matrix and transform the entire orbital space before truncation.

At a common occupation cutoff, the number of discarded virtual orbitals depends on the density matrix [Table~\ref{tab:virtual-density-comparison}(a)]. For example, at a cutoff of $5\times10^{-3}$, dirMP2 yields a smaller GF2 total-energy error than either MP2 or $G_0W_0$, but retains more than twice as many virtual orbitals. The error at a fixed cutoff thus reflects both the size and the composition of the retained space.

To compare virtual spaces of equal size, we discard the same number of orbitals from each set, starting with the least occupied natural orbitals or the highest-energy UHF virtual orbitals [Table~\ref{tab:virtual-density-comparison}(b)]. For the UHF reference, we obtain the virtual orbital energies by diagonalizing the spin-averaged Fock matrix in the virtual subspace.

At both sizes tested, the three selections based on correlated densities yield similar GF2 total-energy errors and substantially improve upon selection by UHF orbital energy. For hydrogen fluoride, $G_0W_0$ gives the smallest error in both comparisons. We use the $G_0W_0$ density in the subsequent benchmarks because it allows us to select a compact virtual space directly from the Green's function with accuracy comparable to that of the MP2-based selections, without a separate MP2 calculation.

%At a common occupation cutoff, the number of discarded virtual NOs can vary with the density matrix [Table~\ref{tab:virtual-density-comparison}(a)]. 
%All RHF virtual occupations are zero, so every positive cutoff gives $N_{\mathrm{trunc}}=40$ and $\Delta E_{\mathrm{corr}}=292.14$~mHa.
%To compare virtual spaces of equal size, we discard the same number of virtual orbitals from each set, starting with the least occupied NOs or the highest-energy canonical RHF orbitals [Table~\ref{tab:virtual-density-comparison}(b)]. \added{For both sizes tested, the three NO selections yield CCSD correlation-energy errors within 1~mHa of one another and about one-third as large as those obtained with canonical RHF orbitals. Although this comparison concerns the CCSD correlation energy rather than GF2 ionization potentials, it demonstrates that the $G_0W_0$ density provides a compact representation of the correlated virtual space comparable to those obtained from MP2 and direct MP2.}

\subsection{Effect of core freezing on first IPs}
\begin{figure}[!htbp]
\centering
\includegraphics[width=\columnwidth]{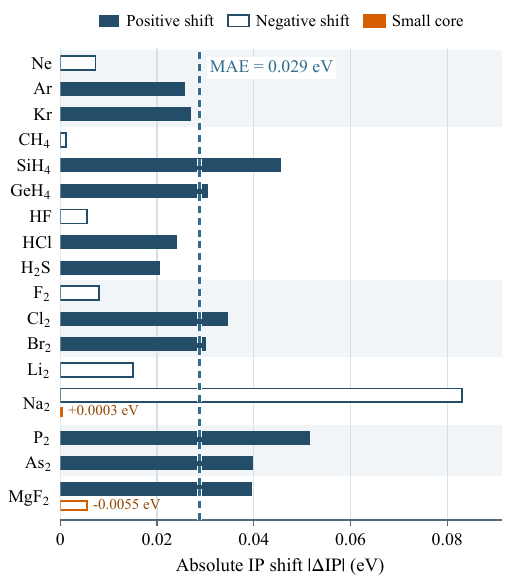}
\caption{Absolute FC shifts in the first IP relative to full-space GF2 with all virtual orbitals retained. Blue bars show the large-core results. Filled and open bars indicate positive and negative shifts, respectively.  For Na$_2$ and MgF$_2$, the small-core results, listed in orange, appear below the  corresponding blue bars, with their signed shifts labeled in eV.  The dashed line marks the large-core mean absolute error.}
\label{fig:core_no}
\end{figure}

\begin{figure*}[t]
\centering
\includegraphics[width=\textwidth]{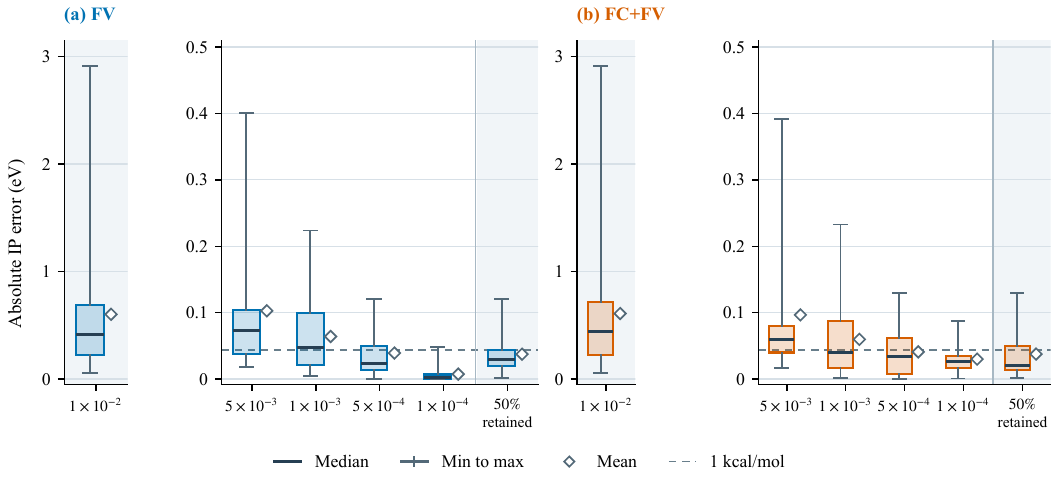}
\caption{Distributions of absolute IP errors relative to full-space GF2 across all 17 systems for (a) FV and (b) FC+FV. Boxes span the interquartile range, horizontal lines mark medians, whiskers show the observed minimum and maximum, and open diamonds mark means. The $1\times10^{-2}$ cutoff uses a separate linear scale extending to 3~eV; the remaining selections share a linear scale extending to 0.5~eV in both methods.}
\label{fig:threshold}
\end{figure*}

In Figure~\ref{fig:core_no}, we show the FC IP shifts relative to full-space GF2 with all virtual orbitals retained.
In the present FC approximation, the chemical-core definition determines the number of frozen orbitals, whereas the natural occupations determine their identities. The frozen-core subspace is therefore defined directly in the NO representation rather than inherited from the canonical HF orbitals. The large-core partition excludes 9.4\% of the spatial orbitals from the dynamical self-energy on average. The mean absolute error (MAE) is 0.029~eV and the mean signed error is $+0.015$~eV. Na$_2$ has the largest negative shift ($-0.083$~eV) and P$_2$ the largest positive shift ($+0.052$~eV).
%\deleted{, followed in magnitude by SiH$_4$ ($+45.6$~meV), As$_2$ ($+39.9$~meV), and MgF$_2$ ($+39.6$~meV)}.

We specifically test the small-core partition for the alkali and alkaline-earth compounds (Na$_2$ and MgF$_2$), as these elements typically exhibit significant errors with a large-core approximation due to strong subvalence correlation.\cite{Partridge1983CoreValence,Iron2003Subvalence,Minenkov2017Subvalence} 
%The Li$_2$ small-core partition freezes zero orbitals and therefore reproduces the full-space GF2 result by construction. 
For Na$_2$ and MgF$_2$, retaining the Na and Mg $2s,2p$ semicore shells reduces the absolute first-IP shifts from 0.083 to 0.0003~eV and from 0.040 to 0.006~eV, respectively.
%\deleted{The core-size dependence is largest for Na$_2$. In the small-core partition we freeze no orbital on Li and only $1s$ on Na and Mg. The large-core partition also freezes $1s$ on Li and $2s,2p$ on Na and Mg. Each F retains the same frozen $1s$ orbital in both MgF$_2$ calculations. The signed small-core shifts for Li$_2$, Na$_2$, and MgF$_2$ are $0$, $+0.0003$, and $-0.006$~eV, respectively, compared with $-0.015$, $-0.083$, and $+0.040$~eV for the large core.}
%\deleted{The zero for Li$_2$ follows directly from its all-electron small-core space. The changes for Na$_2$ and MgF$_2$ are consistent with the documented importance of subvalence correlation in alkali and alkaline-earth compounds\mbox{\cite{Partridge1983CoreValence,Iron2003Subvalence,Minenkov2017Subvalence}}. We use the large-core partition for all subsequent FC and FC+FV comparisons.}

\subsection{Virtual-truncation convergence and selection criteria}
\begin{table}[!t]
\caption{Orbital truncation and first-IP errors relative to full-space GF2. The truncation percentage is the mean fraction of spatial orbitals excluded from the dynamical self-energy across the 17 systems.}
\label{tab:matched}
\begin{ruledtabular}
	\begin{tabular}{llrrrr}
		Method & Selection &\shortstack{\% Orb.\\trunc.} & \shortstack{Mean\\signed\\(eV)} & \shortstack{Mean\\abs.\\(eV)} & \shortstack{Max.\\abs.\\(eV)}\\
		\hline
		FC & All virtuals & 9.4 & 0.015 & 0.029 & 0.083\\
		\hline
		FV & $1\times10^{-2}$ & 74.3 & 0.585 & 0.602 & 2.913\\
		& $5\times10^{-3}$ & 67.9 & -0.049 & 0.103 & 0.401\\
		& $1\times10^{-3}$ & 43.1 & -0.047 & 0.064 & 0.224\\
		& $5\times10^{-4}$ & 33.4 & -0.034 & 0.039 & 0.120\\
		& $1\times10^{-4}$ & 10.5 & -0.001 & 0.007 & 0.048\\
		& 50\% retained & 40.3 & -0.034 & 0.037 & 0.120\\
		\hline
		FC+FV & $1\times10^{-2}$ & 83.7 & 0.592 & 0.609 & 2.913\\
		& $5\times10^{-3}$ & 77.3 & -0.042 & 0.097 & 0.391\\
		& $1\times10^{-3}$ & 52.5 & -0.038 & 0.060 & 0.233\\
		& $5\times10^{-4}$ & 42.8 & -0.018 & 0.041 & 0.130\\
		& $1\times10^{-4}$ & 19.9 & 0.014 & 0.030 & 0.088\\
		& 50\% retained & 49.7 & -0.026 & 0.038 & 0.130\\
	\end{tabular}
\end{ruledtabular}
\end{table}

\begin{figure*}[t]
\centering
\includegraphics[width=0.92\textwidth]{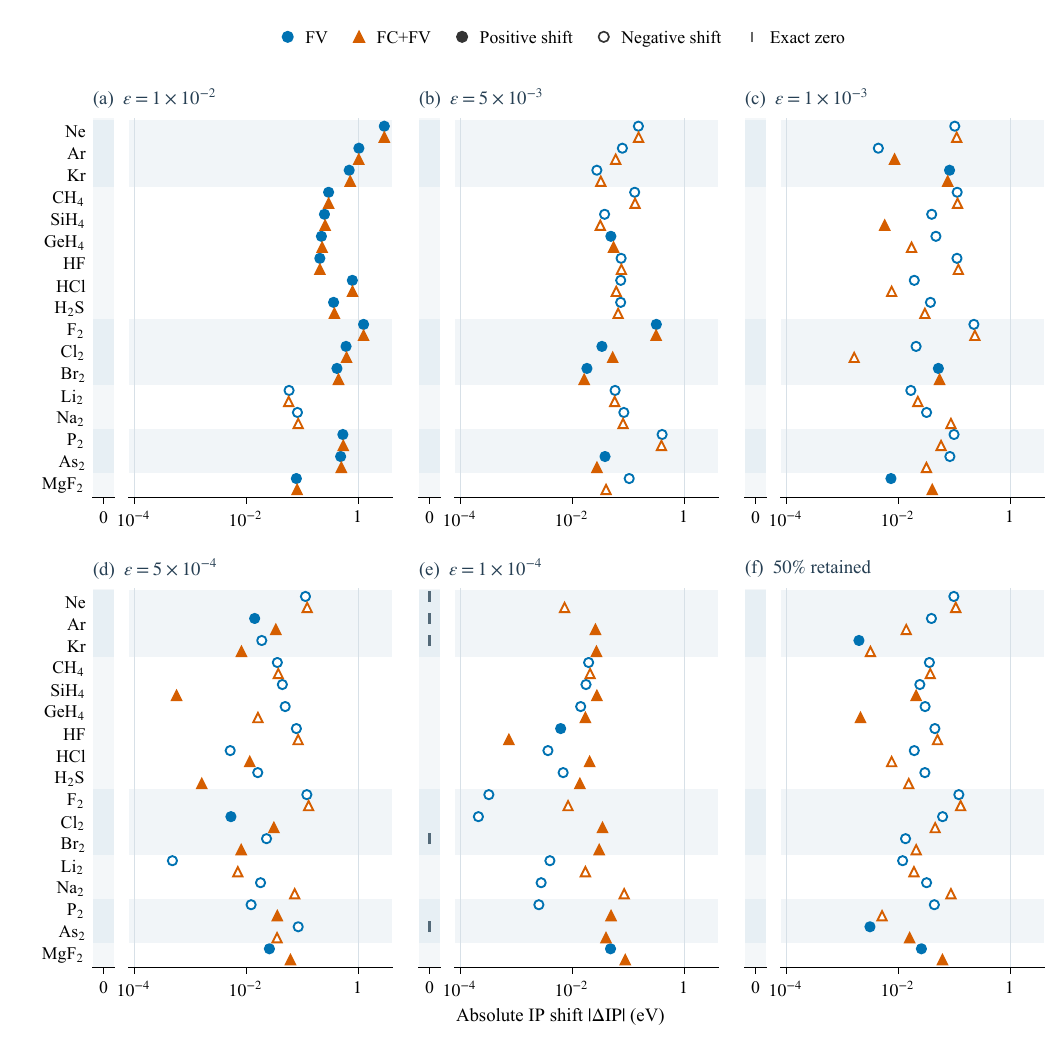}
\caption{
	System-resolved IP shifts relative to full-space GF2 for all 17 systems, comparing FV (blue circles) with FC+FV (orange triangles) within each panel. Panels (a)--(e) show the five labelled occupation cutoffs. Panel (f) shows the separate 50\%-retained selection. Horizontal position gives the absolute shift in eV on identical true logarithmic axes. Shaded strips at the left of each panel contain exact zeros. Filled markers indicate positive shifts and open markers negative shifts.}
\label{fig:system_comparison}
\end{figure*}

To test whether retaining more virtual NOs systematically recovers the full-space IP, in Fig.~\ref{fig:threshold}(a) and Table~\ref{tab:matched}, we compare five occupation cutoffs and a fixed 50\%-retained virtual selection across all 17 systems. In Figure~\ref{fig:system_comparison}, we resolve the individual responses and pair FV with FC+FV at every selection, exposing sign and magnitude differences that aggregate metrics obscure.

Tightening the virtual cutoff from $1\times10^{-2}$ to $1\times10^{-4}$ reduces the mean fraction of the spatial basis removed from 74.3\% to 10.5\% and lowers the
FV MAE from 0.602 to 0.007~eV, respectively. Over the same range, the maximum absolute error drops from 2.91~eV for Ne at $1\times10^{-2}$ to 0.048~eV for MgF$_2$ at $1\times10^{-4}$. Enlarging the retained virtual space systematically restores dynamical correlation and confirms $G_0W_0$ occupation ordering as an effective guide for recovering full-space GF2 results.

The FV row at $1\times10^{-4}$ virtual cutoff  is the only one that includes systems with no frozen orbitals (Ne, Ar, Kr, Br$_2$, and As$_2$) since all virtual NO occupations in these systems are above the virtual cutoff of $1\times10^{-4}$.
Restricting the average to the 12 systems with at least one frozen virtual orbital raises the MAE from 0.007 to 0.011~eV at each tested broadening ($\eta=0.001$, 0.0025, and 0.005~a.u.). 
For Ne, the absolute error rises from 0.102 to 0.114~eV between $1\times10^{-3}$ and $5\times10^{-4}$ before vanishing at $1\times10^{-4}$. For MgF$_2$, the signed shifts at those three cutoffs are $+0.007$, $+0.026$, and $+0.048$~eV. Occupation ordering thus governs aggregate convergence without guaranteeing variational IP behavior for every system.

At intermediate accuracy, the fixed-fraction rule proves competitive with, and on average more accurate than, the $5\times10^{-4}$ virtual cutoff. Retaining 50\% of the virtual NOs yields an FV MAE of 0.037~eV, compared with 0.039~eV at the $5\times10^{-4}$ virtual cutoff. The 50\% occupation retention rule removes 40.3\% of the full spatial basis on average. The $5\times10^{-4}$ virtual cutoff removes 39.3\% of the virtual NOs on average, corresponding to 33.4\% of the full spatial basis. Both the occupation cutoff and the fixed-fraction rule place the average FV error at or below the 1~kcal/mol mark, setting a clean baseline against which combined core and virtual truncation can be judged.

\subsection{Accuracy of combined core and virtual freezing (FC+FV)}
\label{sec:virtual_addivivity}

For the FC+FV approximation, MAE lies between 0.609~eV at the loosest cutoff and 0.030~eV at the tightest, as shown in Table~\ref{tab:matched} and Fig.~\ref{fig:threshold}(b). At the tightest cutoff, MgF$_2$ ($+0.088$~eV) and Na$_2$ ($-0.084$~eV) have the largest absolute shifts.

%At the $5\times10^{-4}$ virtual cutoff, FC+FV removes 42.8\% of the spatial basis on average and gives an MAE of 0.041~eV, below 1~kcal/mol. 
FV with a virtual cutoff of \(5\times10^{-4}\) combined with FC reduces the spatial basis by an average of 42.8\%, while maintaining an MAE of just 0.041~eV (less than 1~kcal/mol).

At $1\times10^{-4}$ virtual cutoff, combined FC+FV approximations increase the average fraction of the basis removed from 10.5\% when only the FV approximation is used to 19.9\% when both FC and FV are applied, resulting in the MAE rising from 0.007 to 0.030~eV. The mean signed errors for FC, FV, and FC+FV are $+0.015$, $-0.001$, and $+0.014$~eV, respectively. Thus, once the virtual space is sufficiently complete, core freezing accounts for most of the residual IP error.

The system-resolved shifts, illustrated in Fig.~\ref{fig:system_comparison}(e), show how the two restrictions interact. At $1\times10^{-4}$ cutoff, the combined FC+FV approximation in Na$_2$ ($-0.084$~eV) closely tracks its FC shift ($-0.083$~eV). Ar, As$_2$, Br$_2$, and Kr recover their full-space GF2 IPs under FV alone and retain positive shifts under FC+FV. In MgF$_2$, the FC and FV shifts reinforce each other ($+0.040$ and $+0.048$~eV), giving a combined shift of $+0.088$~eV. In P$_2$, a $-0.0025$~eV FV shift partly offsets the $+0.052$~eV FC shift, giving $+0.049$~eV. The cancellation is nearly complete in hydrogen fluoride, where separate FC and FV shifts of $-0.0055$ and $+0.0062$~eV yield a combined shift of $+0.0007$~eV.

Consequently, combined FC+FV benchmarks must always be evaluated alongside separate FC and FV controls. Accurate virtual recovery does not validate core freezing, and a small combined shift may reflect error cancellation rather than individually negligible approximations.

% It felt a bit off to have a really small subsection to discuss results of the SI
% These results are related to the previous subsections so I just merged them.
%\subsection{Additivity and spectral reliability}\label{sec:additivity}

Because FC and FV modify the same self-consistent Green's function and dynamical self-energy, their shifts need not add linearly. To test whether the core and virtual errors decouple across the selection grid, we define the signed departure from additivity on the 17 systems as
\begin{equation}
d = \Delta\mathrm{IP}_{\mathrm{FC+FV}} - \Delta\mathrm{IP}_{\mathrm{FC}} - \Delta\mathrm{IP}_{\mathrm{FV}}.
\end{equation}
Figure~S1 of the \SupInf\ compares the jointly calculated FC+FV shifts with $\Delta\mathrm{IP}_{\mathrm{FC}} + \Delta\mathrm{IP}_{\mathrm{FV}}$ for all six selections. Panels (c) and (e) show the $1\times10^{-3}$ and $1\times10^{-4}$ cutoffs, respectively. Table~S4 summarizes the departures from additivity, and Fig.~S2 shows the per-system residuals.

The mean absolute departure is 0.022~eV at $1\times10^{-2}$ and 0.024~eV at $5\times10^{-3}$, then falls to 0.011 and 0.005~eV at $1\times10^{-3}$ and $5\times10^{-4}$, respectively. Retaining 50\% of the virtual orbitals gives a mean absolute departure of 0.011~eV and a maximum of 0.038~eV for Br$_2$. Na$_2$ has the largest departure across the six selections (0.086~eV at $5\times10^{-3}$). At the tightest cutoff the maximum is 0.002~eV for Li$_2$.

%At the tightest cutoff, the mean absolute departure from additivity is 0.0003~eV. At this scale, the residuals should be interpreted in light of the sensitivity of the first quasiparticle peak position to analytic continuation.\cite{Fei:Nevanlinna:2021,huangRobustAnalyticContinuation2023}
%At intermediate accuracy, the fixed-fraction rule proves competitive with, and on average more accurate than, the $5\times10^{-4}$ occupation threshold. Retaining 50\% of the virtual NOs yields an FV MAE of \replaced{0.036~eV with a maximum of 0.120~eV, compared with an MAE of 0.042~eV at $5\times10^{-4}$,}{0.037~eV, compared with 0.039~eV at $5\times10^{-4}$.} \deleted{where 11 of 19 systems fall within 1~kcal/mol.} \added{The 50\% retention rule removes 40.3\% of the full spatial basis on average. The $5\times10^{-4}$ occupation cutoff removes 39.3\% of the virtual NOs on average, corresponding to 33.4\% of the full spatial basis.} Both selections place the average FV error at or below the 1~kcal/mol mark, setting a clean baseline against which combined core and virtual truncation can be judged.

At the tightest cutoff, the mean absolute departure from additivity is 0.0003~eV. At this scale, the residuals should be interpreted in light of the sensitivity of the first quasiparticle peak position to analytic continuation.\cite{Fei:Nevanlinna:2021,huangRobustAnalyticContinuation2023}

%\ANT{I'm not sure this paragraph is meaningful in this context. Here you are considering only well-defined quasiparticle peak of the first IP. There is no peak reassignement problem due to shake-up satellites. You can keep the sentence on analytic continuation sensitivity.}
\deleted{
Molecular removal spectra can contain both primary quasiparticle peaks and shake-up satellites,\cite{Marie:Loos:ionization:2024} and analytic continuation from Matsubara to real frequencies is inherently ill-conditioned.\cite{Fei:Nevanlinna:2021,huangRobustAnalyticContinuation2023} Peak tables alone cannot separate genuine self-consistent shifts from peak reassignment or continuation sensitivity; fully resolved spectra and numerical stability checks are therefore required before attributing small nonmonotonic variations or meV-scale departures from additivity to a specific correlation mechanism.}

\subsection{Reduction of computational cost}\label{sec:cost}

%\ANT{There is no need to report the geometric mean as it basically tells the same information as the arithmetic mean here.}

\begin{table}[!t]
\caption{Mean time savings and speedups for the dynamical self-energy evaluation per GF2 iteration relative to full-space GF2. The averages include 17 systems, except for FC+FV at $5\times10^{-4}$, for which timings are available for 16 systems.}
\label{tab:gf2-truncation-speedup}
\begin{ruledtabular}
	\begin{tabular}{llrr}
		Method & Selection & \shortstack{Mean time\\saved (\%)} & \shortstack{Mean\\speedup ($\times$)}\\
		\hline
		FC & All virtuals & 6.4 & 1.1\\
		\hline
		FV & $1\times10^{-2}$ & 73.5 & 4.4\\
		& $5\times10^{-3}$ & 67.0 & 3.5\\
		& $1\times10^{-3}$ & 42.1 & 1.9\\
		& $5\times10^{-4}$ & 32.1 & 1.6\\
		& $1\times10^{-4}$ & 9.3 & 1.1\\
		& 50\% retained & 39.1 & 1.7\\
		\hline
		FC+FV & $1\times10^{-2}$ & 84.0 & 6.9\\
		& $5\times10^{-3}$ & 76.4 & 4.7\\
		& $1\times10^{-3}$ & 51.8 & 2.2\\
		& $5\times10^{-4}$ & 42.6 & 1.8\\
		& $1\times10^{-4}$ & 24.8 & 1.4\\
		& 50\% retained & 49.5 & 2.0\\
	\end{tabular}
\end{ruledtabular}
\end{table}

The formal GF2 scaling of $\mathcal{O}(n_\tau N^5)$ obscures the size of the density-fitting auxiliary basis, assuming that it grows linearly with the orbital dimension $N$ and its growth can be illustrated by a constant pre-factor (not included in the actual scaling).
%\trashant{An estimate based solely on the fraction of orbitals retained therefore omits dimensions that enter the contractions. Quantifying the contribution of individual operations to the timed step would require profiling the dynamical self-energy evaluation.}
In the present calculations, the orbital truncations, such as FC, FV, or FC+FV, only reduce the number of spatial orbitals entering the dynamical self-energy evaluation in Eq.~\eqref{eq:gf2}, while not altering the number of the auxiliary basis functions and the imaginary-time grid.

In Table~\ref{tab:gf2-truncation-speedup}, for various approximations, we summarize the wall time of the dynamical GF2 self-energy evaluation per iteration. Each evaluation is timed by taking the maximum wall time across MPI ranks. For each system $i$, we compute the speedup $t_{i,\mathrm{full}}/t_{i,\mathrm{trunc}}$ and the fractional time saved $1-t_{i,\mathrm{trunc}}/t_{i,\mathrm{full}}$ from the per-iteration timings. We report the arithmetic means of the per-system speedups and fractional time savings.
%Each system contributes equally to the summary statistics.

\begin{figure}[t]
\centering
\includegraphics[width=\columnwidth]{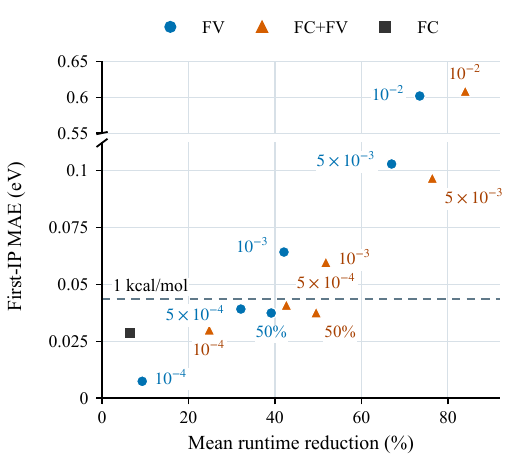}
\caption{Mean absolute first-IP error versus mean reduction in dynamical self-energy wall time per GF2 iteration, relative to full-space GF2. The vertical axis uses separate linear ranges to show the $1\times10^{-2}$ results above the other selections. The dashed line marks 1~kcal/mol (0.0434~eV).}
\label{fig:ip_accuracy_cost}
\end{figure}

In Figure~\ref{fig:ip_accuracy_cost}, we list the combined IP errors and timings. At $1\times10^{-4}$ cutoff, FV gives the smallest MAE (0.007~eV) and saves 9.3\% of the dynamical self-energy evaluation time on average. FC alone gives a larger MAE (0.029~eV) and a smaller mean saving (6.4\%). At 50\% virtual retention, adding FC increases the mean time saved from 39.1\% to 49.5\% and changes the MAE from 0.0374 to 0.0376~eV. This FC+FV selection gives the largest mean runtime reduction among the tested settings with an MAE below 1~kcal/mol. At 50\% retention, the absolute IP shifts are within 1~kcal/mol for 12 of 17 systems with FV and 11 of 17 with FC+FV.

At the loosest cutoff of $1\times10^{-2}$, FV and FC+FV reduce the dynamical self-energy evaluation time by 73.5\% and 84.0\% on average, respectively. Their MAEs rise to 0.602 and 0.609~eV.

On average, retaining 50\% of the virtual NOs excludes 40.3\% of spatial orbitals from the dynamical self-energy evaluation and yields a mean speedup factor of $1.7$.

Since the approximations studied here rely only on the truncation of the orbital space, in the future, combining such approximations with a compression of the density-fitting basis using natural auxiliary functions could further reduce the cost of the self-energy evaluation.\cite{Kallay:NAF:2014,Kallay:NO-CC2:2017,Tolle:GW:NAF:2024}

%For FV at 50\% retention, removing 40.3\% of the spatial orbitals gives a geometric mean speedup of approximately $1.6\times$. The formal $\mathcal{O}(n_\tau N^5)$ scaling assumes that the density-fitting auxiliary dimension grows with the orbital dimension $N$. For a given system, the orbital mask reduces the spatial indices in Eq.~\eqref{eq:gf2}, while the auxiliary basis and imaginary-time grid are set independently. 

\section{Conclusion}
We have investigated FC, FV, and FC+FV truncations of the dynamical self-energy in fully self-consistent GF2 across 17 closed-shell systems from the GW100 set in the def2-TZVPP basis set. Using a fixed NO basis, constructed from the correlated $G_0W_0$@HF density matrix, we retain the full orbital space in the static self-energy and Dyson equation throughout self-consistency  while relying on the truncation of the orbital space necessary for the evaluation of the self-energy. This formulation allows us to examine how restricting dynamical correlation in different orbital subspaces affects valence IPs.

%Our results reveal a pronounced asymmetry between FC and FV truncations.
Natural occupations provide an effective criterion for identifying virtual NOs whose contributions to valence IPs are small. Expanding the retained virtual space systematically improves the average agreement with full-space GF2, although convergence need not be monotonic for individual systems.
Retaining 50\% of the virtual NOs reduces the computational time for the dynamical self-energy evaluation by 40\% on average while yielding an IP MAE of 0.04~eV.
This selection offers a favorable balance between computational efficiency and accuracy.

FC provides comparatively modest computational savings and introduces errors that persist as the virtual space approaches completeness.
At the tightest virtual occupation cutoff of $1\times10^{-4}$, the IP MAE increases from 0.007~eV for FV to 0.030~eV for FC+FV.
These findings highlight the importance of retaining core correlation when high accuracy is required and identify FV as the primary source of computational savings in the systems studied.

An important finding concerns the interplay between FC and FV within self-consistent GF2. Both approximations modify the same interacting Green's function and consequently influence subsequent self-energy updates.
Nevertheless, their contributions to the IP error become nearly additive as the virtual space expands, with the mean absolute departure from additivity falling to 0.0003~eV at the tightest occupation cutoff. Opposing contributions can still lead to substantial error cancellation in individual systems.
Assessing FC and FV independently is therefore essential for establishing the reliability of FC+FV calculations.

Overall, our results establish virtual NO truncation as an effective strategy for reducing the computational cost of self-consistent GF2 while preserving the accuracy of valence IPs. The ability to construct a compact orbital space from a single $G_0W_0$ calculation and retain it throughout self-consistency makes this approach particularly attractive for larger molecular systems.
Future work should assess the computational savings across the complete GF2 workflow, including NO construction and integral transformation, and investigate the transferability of occupation-based selection criteria to larger basis sets, electron affinities, deeper ionization energies, and open-shell systems.

\section*{Acknowledgments}
M. W. and D. Z. were supported by the Center for Scalable Predictive Methods for Excitations and Correlated Phenomena (SPEC), which is funded by the U.S. Department of Energy (DOE), Office of Science, Basic Energy Sciences (BES), Chemical Sciences, Geosciences, and Biosciences Division (CSGB), as part of the Computational Chemical Sciences (CCS) program under FWP 70942 at Pacific Northwest National Laboratory (PNNL), a multi-program national laboratory operated for DOE by Battelle.

A. M. was supported by the National Science Center of Poland grant: Opus 27 ``Ab-initio Green’s function methods for modeling magnetic compounds with strong spin orbit coupling'', DEC-2024/53/B/ST4/02791.

\section*{Data Availability Statement}
The data supporting the findings of this study are available within the article and its \SupInf.

\section*{Supplementary Information}
The \SupInf\ provides GW100 identifiers, orbital counts, full-space GF2 IPs, and signed FC, FV, and FC+FV shifts for all 17 systems (Tables~S1--S3), along with an analysis of additivity (Table~S4 and Figs.~S1 and S2).

\section*{References}
\bibliography{refs/ab_initio, refs/abbr, refs/alg, refs/other_ref, refs/analysis, refs/basis, refs/cc, refs/crit_temp, refs/dft, refs/eff_ham, refs/finite_size, refs/gf2, refs/grid, refs/group, refs/gw, refs/gw100, refs/nuclear, refs/programs, refs/rdm, refs/ri_cholesky, refs/so, refs/textbooks, refs/thc, refs/tt_tci,refs/theorems, refs/intermol_int, refs/mol_magnets, refs/no}
\end{document}

\maketitle
	\let\url\savedurl
	\clearpage
	\singlespacing
	\setlength{\intextsep}{8pt}
	\section{Benchmark systems and first ionization potentials}
	\label{app:benchmark}
	We report first ionization potentials (IPs) and signed shifts $\Delta\mathrm{IP}_X=\mathrm{IP}_X-\mathrm{IP}_{\mathrm{full}}$. All comparisons use the same natural orbital (NO) basis for each system, 60\,001 frequency points, and $\eta=0.001$~Ha.
	
	\begin{table}[!htb]
		\small\singlespacing
		\centering
		\caption{GW100 identifiers, spatial orbital counts, full-space GF2 IPs, and frozen-core (FC) shifts. $N_{\mathrm{full}}$ and $N_{\mathrm{core}}$ count all spatial orbitals and frozen core orbitals, respectively.}
		\label{tab:membership}
		\setlength{\tabcolsep}{3pt}
		\renewcommand{\arraystretch}{0.92}
		\vspace{-1.3\baselineskip}
		\begin{tabular*}{\linewidth}{@{\extracolsep{\fill}}lrrrrr@{}}
			\hline\hline
			System & GW100 & $N_{\mathrm{full}}$ & $N_{\mathrm{core}}$ & $\mathrm{IP}_{\mathrm{full}}$ (eV) & $\Delta\mathrm{IP}_{\mathrm{FC}}$ (eV)\\
			\hline
			Ar & 3 & 42 & 5 & $14.7950$ & $+0.0258$\\
			As$_2$ & 15 & 96 & 18 & $7.9953$ & $+0.0399$\\
			Br$_2$ & 18 & 96 & 18 & $9.3237$ & $+0.0301$\\
			Cl$_2$ & 17 & 84 & 10 & $9.9721$ & $+0.0348$\\
			F$_2$ & 16 & 62 & 2 & $13.0029$ & $-0.0080$\\
			GeH$_4$ & 40 & 104 & 9 & $11.9411$ & $+0.0306$\\
			HCl & 53 & 56 & 5 & $11.7463$ & $+0.0240$\\
			HF & 52 & 45 & 1 & $14.6768$ & $-0.0055$\\
			H$_2$S & 51 & 70 & 5 & $9.4656$ & $+0.0206$\\
			Kr & 4 & 48 & 9 & $13.3435$ & $+0.0269$\\
			Li$_2$ & 7 & 38 & 2 & $4.8756$ & $-0.0150$\\
			MgF$_2$ & 55 & 94 & 7 & $12.1173$ & $+0.0396$\\
			CH$_4$ & 20 & 87 & 1 & $13.5636$ & $-0.0011$\\
			Ne & 2 & 31 & 1 & $20.1899$ & $-0.0073$\\
			P$_2$ & 14 & 84 & 10 & $8.6998$ & $+0.0516$\\
			SiH$_4$ & 39 & 98 & 5 & $12.3052$ & $+0.0456$\\
			Na$_2$ & 8 & 64 & 10 & $4.5626$ & $-0.0830$\\
			\hline\hline
		\end{tabular*}
	\end{table}
	
	\begin{table}[!htb]
		\small\singlespacing
		\centering
		\caption{Frozen-virtual (FV) shifts in eV for five spin-summed occupation cutoffs and a fixed fraction retaining the $\lceil N_{\mathrm{virt}}/2\rceil$ most highly occupied virtual NOs.}
		\label{tab:ip-fv}
		\setlength{\tabcolsep}{3pt}
		\renewcommand{\arraystretch}{0.92}
		\vspace{-1.3\baselineskip}
		\begin{tabular*}{\linewidth}{@{\extracolsep{\fill}}lrrrrrr@{}}
			\hline\hline
			System & $1\times10^{-2}$ & $5\times10^{-3}$ & $1\times10^{-3}$ & $5\times10^{-4}$ & $1\times10^{-4}$ & 50\% retained\\
			\hline
			Ar & $+1.0243$ & $-0.0782$ & $-0.0044$ & $+0.0141$ & $0.0000$ & $-0.0390$\\
			As$_2$ & $+0.4840$ & $+0.0383$ & $-0.0833$ & $-0.0844$ & $0.0000$ & $+0.0031$\\
			Br$_2$ & $+0.4156$ & $+0.0182$ & $+0.0519$ & $-0.0229$ & $0.0000$ & $-0.0134$\\
			Cl$_2$ & $+0.6038$ & $+0.0337$ & $-0.0207$ & $+0.0053$ & $-0.0002$ & $-0.0617$\\
			F$_2$ & $+1.2426$ & $+0.3166$ & $-0.2237$ & $-0.1204$ & $-0.0003$ & $-0.1204$\\
			GeH$_4$ & $+0.2194$ & $+0.0487$ & $-0.0469$ & $-0.0494$ & $-0.0141$ & $-0.0300$\\
			HCl & $+0.7826$ & $-0.0731$ & $-0.0192$ & $-0.0051$ & $-0.0037$ & $-0.0192$\\
			HF & $+0.2054$ & $-0.0742$ & $-0.1116$ & $-0.0783$ & $+0.0062$ & $-0.0449$\\
			H$_2$S & $+0.3618$ & $-0.0729$ & $-0.0374$ & $-0.0160$ & $-0.0068$ & $-0.0298$\\
			Kr & $+0.6881$ & $-0.0274$ & $+0.0821$ & $-0.0188$ & $0.0000$ & $+0.0020$\\
			Li$_2$ & $-0.0579$ & $-0.0579$ & $-0.0167$ & $-0.0005$ & $-0.0040$ & $-0.0119$\\
			MgF$_2$ & $+0.0783$ & $-0.1037$ & $+0.0074$ & $+0.0258$ & $+0.0481$ & $+0.0258$\\
			CH$_4$ & $+0.2947$ & $-0.1299$ & $-0.1125$ & $-0.0358$ & $-0.0195$ & $-0.0358$\\
			Ne & $+2.9134$ & $-0.1513$ & $-0.1018$ & $-0.1138$ & $0.0000$ & $-0.0980$\\
			P$_2$ & $+0.5295$ & $-0.4013$ & $-0.0988$ & $-0.0122$ & $-0.0025$ & $-0.0439$\\
			SiH$_4$ & $+0.2488$ & $-0.0377$ & $-0.0394$ & $-0.0439$ & $-0.0175$ & $-0.0242$\\
			Na$_2$ & $-0.0818$ & $-0.0831$ & $-0.0319$ & $-0.0179$ & $-0.0028$ & $-0.0319$\\
			\hline\hline
		\end{tabular*}
	\end{table}
	
	\clearpage
	
	\begin{table}[!htb]
		\small\singlespacing
		\centering
		\caption{Signed first-IP shifts (eV) for combined core and virtual freezing (FC+FV) relative to full-space GF2. The core counts are given in Table~\ref{tab:membership} and the virtual selections are the same as in Table~\ref{tab:ip-fv}.}
		\label{tab:ip-fcfv}
		\setlength{\tabcolsep}{3pt}
		\renewcommand{\arraystretch}{0.92}
		\vspace{-1.3\baselineskip}
		\begin{tabular*}{\linewidth}{@{\extracolsep{\fill}}lrrrrrr@{}}
			\hline\hline
			System & $1\times10^{-2}$ & $5\times10^{-3}$ & $1\times10^{-3}$ & $5\times10^{-4}$ & $1\times10^{-4}$ & 50\% retained\\
			\hline
			Ar & $+1.0186$ & $-0.0593$ & $+0.0085$ & $+0.0335$ & $+0.0258$ & $-0.0138$\\
			As$_2$ & $+0.4967$ & $+0.0275$ & $-0.0318$ & $-0.0354$ & $+0.0399$ & $+0.0159$\\
			Br$_2$ & $+0.4424$ & $+0.0163$ & $+0.0545$ & $+0.0081$ & $+0.0301$ & $-0.0208$\\
			Cl$_2$ & $+0.6162$ & $+0.0525$ & $-0.0016$ & $+0.0310$ & $+0.0346$ & $-0.0455$\\
			F$_2$ & $+1.2422$ & $+0.3136$ & $-0.2328$ & $-0.1295$ & $-0.0084$ & $-0.1295$\\
			GeH$_4$ & $+0.2261$ & $+0.0544$ & $-0.0172$ & $-0.0161$ & $+0.0171$ & $+0.0021$\\
			HCl & $+0.7875$ & $-0.0608$ & $-0.0076$ & $+0.0115$ & $+0.0204$ & $-0.0076$\\
			HF & $+0.2058$ & $-0.0753$ & $-0.1179$ & $-0.0843$ & $+0.0007$ & $-0.0500$\\
			H$_2$S & $+0.3742$ & $-0.0658$ & $-0.0297$ & $+0.0016$ & $+0.0136$ & $-0.0153$\\
			Kr & $+0.7171$ & $-0.0322$ & $+0.0762$ & $+0.0082$ & $+0.0269$ & $-0.0032$\\
			Li$_2$ & $-0.0571$ & $-0.0571$ & $-0.0223$ & $-0.0070$ & $-0.0171$ & $-0.0190$\\
			MgF$_2$ & $+0.0808$ & $-0.0400$ & $+0.0403$ & $+0.0613$ & $+0.0881$ & $+0.0613$\\
			CH$_4$ & $+0.2949$ & $-0.1320$ & $-0.1142$ & $-0.0372$ & $-0.0208$ & $-0.0371$\\
			Ne & $+2.9134$ & $-0.1526$ & $-0.1102$ & $-0.1223$ & $-0.0073$ & $-0.1060$\\
			P$_2$ & $+0.5385$ & $-0.3912$ & $-0.0580$ & $+0.0357$ & $+0.0491$ & $-0.0051$\\
			SiH$_4$ & $+0.2554$ & $-0.0316$ & $+0.0057$ & $+0.0006$ & $+0.0274$ & $+0.0208$\\
			Na$_2$ & $-0.0845$ & $-0.0805$ & $-0.0868$ & $-0.0731$ & $-0.0844$ & $-0.0868$\\
			\hline\hline
		\end{tabular*}
	\end{table}
	
	\section{Additivity of core and virtual truncation}
	\label{app:systemfigures}
\begin{figure}[!htbp]
		\singlespacing
		\centering
		\includegraphics[width=\textwidth]{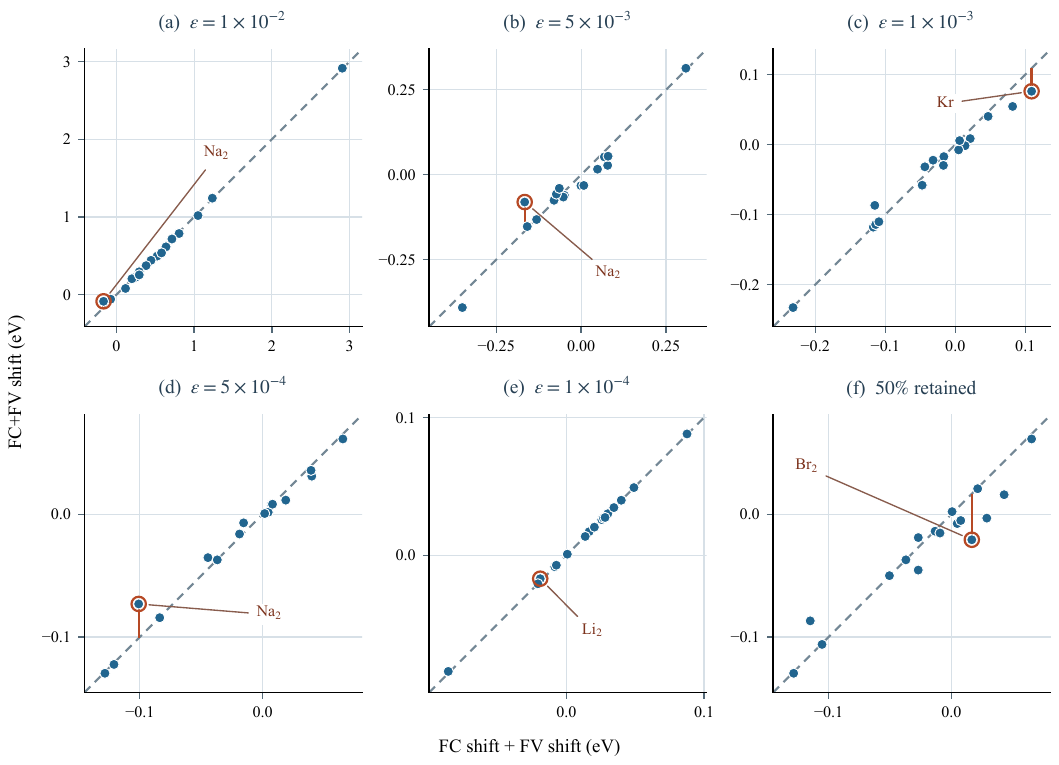}
		\caption{Complete threshold-dependent comparison of jointly calculated FC+FV IP shifts with the sum of the separately calculated FC and FV shifts, relative to full-space GF2. Each blue circle represents one of the 17 systems. Panels (a)--(e) show $1\times10^{-2}$, $5\times10^{-3}$, $1\times10^{-3}$, $5\times10^{-4}$, and $1\times10^{-4}$, in decreasing-cutoff order; panel (f) is the separate 50\%-retained selection. The dashed line is equality, and the system with the largest absolute departure in each panel is labelled. Both axes show signed shifts in eV on linear scales with identical limits within a panel. Limits differ between panels to resolve the tighter selections, so departures must be compared in eV rather than by apparent distance alone. }
		\label{fig:nonaddsystems}
	\end{figure}

\begin{figure}[!htbp]
		\singlespacing
		\centering
		\includegraphics[width=\textwidth]{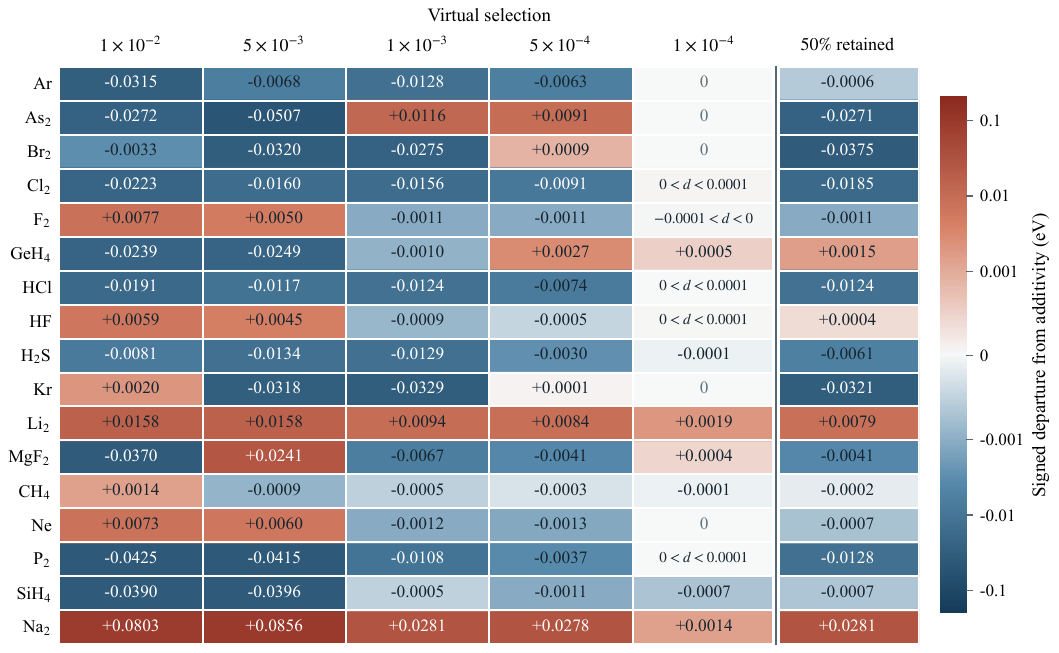}
		\caption{Signed departures from additivity for all 17 matched systems and all six virtual selections, complementing the parity comparison. Each value is the combined IP shift minus the separate FC and FV shifts, in eV. Positive departures are red and negative departures blue; cell labels use four decimal places. Nonzero residuals with magnitudes below 0.00005 eV are labelled $|d|<0.0001$, with their sign shown separately. The symmetric-logarithmic color scale is linear within $\pm0.001$ eV. An exact zero is labelled 0; small nonzero residuals are distinguished from it. Columns are categorical selections rather than a logarithmic coordinate; the 50\%-retained column is separated from the five numeric cutoffs by a divider.}
		\label{fig:nonaddheatmap}
	\end{figure}

	We compute the departure from additivity, $d=\Delta\mathrm{IP}_{\mathrm{FC+FV}}-\Delta\mathrm{IP}_{\mathrm{FC}}-\Delta\mathrm{IP}_{\mathrm{FV}}$, before rounding the shifts in Tables~\ref{tab:membership}--\ref{tab:ip-fcfv}. Table~\ref{tab:nonadddetail} summarizes the results. Figures~\ref{fig:nonaddsystems} and~\ref{fig:nonaddheatmap} show the individual systems.
	\begin{table}[!htb]
		\small\singlespacing
		\centering
		\caption{Magnitude of the departure from additivity on all 17 systems. All quantities are in eV; four decimal places indicate presentation precision, not an uncertainty estimate.}
		\label{tab:nonadddetail}
		\begin{tabular}{lrrr}
			\hline\hline
			Virtual selection & Mean abs. & RMS & Max. abs.\\
			\hline
			$1\times10^{-2}$ & 0.0220 & 0.0295 & 0.0803\\
			$5\times10^{-3}$ & 0.0242 & 0.0320 & 0.0856\\
			$1\times10^{-3}$ & 0.0109 & 0.0148 & 0.0329\\
			$5\times10^{-4}$ & 0.0051 & 0.0083 & 0.0278\\
			$1\times10^{-4}$ & 0.0003 & 0.0006 & 0.0019\\
			50\% retained & 0.0113 & 0.0167 & 0.0375\\
			\hline\hline
		\end{tabular}
	\end{table}
	
	\clearpage
	
	\clearpage
